\documentclass[11pt]{article}

\usepackage[final,nohyperref]{acl}

\usepackage{latexsym}
\usepackage[T2A,T1]{fontenc}
\usepackage[utf8]{inputenc}
\usepackage{times}
\usepackage{inconsolata}

\DeclareUnicodeCharacter{04E2}{\={\CYRI}}
\DeclareUnicodeCharacter{04E3}{\={\cyri}}
\DeclareUnicodeCharacter{04EE}{\={\CYRU}}
\DeclareUnicodeCharacter{04EF}{\={\cyru}}
\usepackage{microtype}
\usepackage{graphicx}
\usepackage{booktabs}
\usepackage{enumitem}
\setlist{nosep,leftmargin=*}

\newcommand{\ModelName}{Saidzoda-Tajik-MarbleNet-VAD}
\newcommand{\HFRepo}{Tohirju/marblenet-vad-tajik}

\newcommand{\MbFp}{2}
\newcommand{\MbFn}{5}

\newcommand{\MbErr}{7}
\newcommand{\MbAcc}{99.8}
\newcommand{\MbPrec}{99.9}
\newcommand{\MbRec}{99.7}
\newcommand{\MbFone}{99.8}
\newcommand{\MbMiss}{0.29}
\newcommand{\MbFa}{0.11}

\newcommand{\SiFp}{49}
\newcommand{\SiFn}{49}

\newcommand{\SiErr}{98}
\newcommand{\SiAcc}{97.2}
\newcommand{\SiPrec}{97.2}
\newcommand{\SiRec}{97.2}
\newcommand{\SiFone}{97.2}
\newcommand{\SiMiss}{2.80}
\newcommand{\SiFa}{2.80}
\newcommand{\EvalN}{3,498}
\newcommand{\EvalSpeechN}{1,749}
\newcommand{\EvalBgN}{1,749}
\newcommand{\ErrRatio}{14}
\newcommand{\FoneGap}{2.6}
\newcommand{\MbFoneLo}{99.6}
\newcommand{\MbFoneHi}{99.9}
\newcommand{\SiFoneLo}{96.6}
\newcommand{\SiFoneHi}{97.7}
\newcommand{\SrcClips}{19,347}
\newcommand{\SrcChunks}{15,130}
\newcommand{\SrcHours}{22.6}
\newcommand{\SpkTotal}{60}
\newcommand{\SpkHeld}{8}
\newcommand{\SpkTrain}{52}
\newcommand{\SpTrainSegs}{119,739}

\newcommand{\SpValSegs}{1,749}
\newcommand{\SpValHours}{0.31}
\newcommand{\BgTrainSegs}{119,740}

\newcommand{\BgValSegs}{1,749}

\newcommand{\AllTrainSegs}{239,479}
\newcommand{\AllTrainHours}{41.91}
\newcommand{\AllValSegs}{3,498}
\newcommand{\AllValHours}{0.61}
\newcommand{\SpTrainHoursAll}{21.26}
\newcommand{\SnrDb}{12}
\newcommand{\SrcRawHours}{36.76}
\newcommand{\GateKeepPct}{66.8}
\newcommand{\GateShards}{12}
\newcommand{\MusanNoise}{774}
\newcommand{\MusanMusic}{660}
\newcommand{\MusanTestPct}{10}
\newcommand{\MusanTrainPct}{90}

\newcommand{\SegMs}{630}
\newcommand{\SampleRateK}{16}
\newcommand{\Batch}{128}
\newcommand{\Lr}{0.01}
\newcommand{\MinLr}{0.001}
\newcommand{\Wd}{0.001}
\newcommand{\Momentum}{0.9}
\newcommand{\WarmupPct}{5}
\newcommand{\Sched}{polynomial hold-decay}
\newcommand{\HoldPct}{45}
\newcommand{\Power}{2.0}
\newcommand{\RectMasks}{5}
\newcommand{\EpochsRef}{150}
\newcommand{\FreqMasks}{2}
\newcommand{\TimeMasks}{2}
\newcommand{\Nmfcc}{64}
\newcommand{\NoiseMin}{-90}
\newcommand{\NoiseMax}{-46}
\newcommand{\ShiftMs}{5}
\newcommand{\Epochs}{100}
\newcommand{\ParamsK}{89.2}
\newcommand{\NemoVer}{2.7.3}
\newcommand{\ValLossFirst}{0.072}
\newcommand{\ValLossFinal}{0.0056}

\newcommand{\ValLossMaxLate}{0.170}
\newcommand{\StepsPerEpoch}{1,871}
\newcommand{\TrainMin}{69}

\newcommand{\SileroVer}{6.2.1}
\newcommand{\SileroThr}{0.5}
\newcommand{\SileroMinSpeech}{250}
\newcommand{\SileroMinSil}{100}
\newcommand{\SileroPad}{30}
\newcommand{\SileroBits}{16}
\newcommand{\SileroRatio}{50}

\title{\ModelName:\\A Voice Activity Detector with \ParamsK{}K Parameters\\for Tajik Read Speech}

\author{Tohir Saidzoda \and Madina Abdusalomzoda \and Abubakr Abdullozoda \\
  \textbf{Amin Jalilov} \and \textbf{Jonibek Kishvarov} \\
  \textbf{Rahmonali Sharopov} \and \textbf{Mariyamkhon Shodyeva} \\
  Saidzoda AI Lab, Saidzoda Engineering Company, Dushanbe, Tajikistan \\
  \texttt{tohir@saidzoda.com}}

\usepackage{fancyhdr}
\fancypagestyle{plain}{\fancyhf{}\fancyhead[L]{\small\textbf{Saidzoda AI Lab}}\fancyfoot[C]{\thepage}}
\begin{document}
\maketitle
\thispagestyle{plain}

\begin{abstract}
A voice activity detector decides which parts of a recording contain speech, and many speech recognition and voice agent pipelines start with one.
We present \ModelName, a MarbleNet voice activity detector with \ParamsK{}K parameters trained from random weights with NVIDIA NeMo on Tajik read speech and on MUSAN noise and music.
It classifies \SegMs{}~ms segments.
We found no other published detector trained on Tajik speech and no published evaluation of Silero VAD on Tajik alone.
On \EvalN{} test segments, half speech from \SpkHeld{} held-out speaker clusters and half background, it reaches an F1 of \MbFone{} with \MbErr{} errors, while the widely used Silero VAD reaches \SiFone{} with \SiErr{} errors on the same segments.
This test is narrow, and the comparison favours our model.
The speech labels come from a pipeline that itself used Silero VAD and a signal-to-noise gate on whole recordings, not from people.
The background segments are MUSAN noise and music only, with no silence and no other speech.
Silero, built for streams, is run here on short isolated segments.
The result shows that a very small model learns this Tajik data well; it does not show that it is a better detector than Silero on real calls, which we did not test.
We release the model and describe the test that is still needed.

\end{abstract}

\section{Introduction}
\label{sec:intro}

Speech recognition, speaker diarization and voice agents all begin by finding the speech in a recording.
A voice activity detector (VAD) that misses speech loses words before recognition starts; one that fires on noise wastes compute and, in a voice agent, can interrupt the system while it speaks.
For Tajik, as for most languages, practitioners use general detectors such as Silero VAD \citep{snakers42021silerovad}, trained on many languages.

Our earlier reports adapted language models to Tajik \citep{saidzoda2026lfm,saidzoda2026qwen3} and built text embedders for Tajik \citep{saidzoda2026e5,saidzoda2026gemmatg} and for Kazakh, Uzbek and Kyrgyz \citep{saidzoda2026caembgemma,saidzoda2026gemmakk,saidzoda2026gemmauz}.
This report turns to a small speech model that runs before them in a voice pipeline: a voice activity detector for Tajik.

We train MarbleNet \citep{jia2021marblenet}, a convolutional segment classifier, from random weights on Tajik read speech and on MUSAN noise and music \citep{snyder2015musan}, and we compare it with Silero VAD on speaker clusters held out from training.
As far as our searches found (Section~\ref{sec:related}), this is the first published detector trained on Tajik speech and the first published evaluation of Silero VAD on Tajik alone; a recent multilingual benchmark may include Tajik, but it reports only pooled scores.

Our contributions are:
\begin{enumerate}
\item \textbf{A released Tajik detector.} \ModelName{} and its full recipe, data counts and training curve (Sections~\ref{sec:data} and~\ref{sec:recipe}).
\item \textbf{A same-segment comparison with Silero VAD}, with the counts behind every rate (Section~\ref{sec:results}).
\item \textbf{An account of what this test cannot show.} The labels, the background data, the segment length and the speaker split all favour our model; we explain how each could contribute to the gap, although the files we have cannot separate them (Section~\ref{sec:discussion}).
\end{enumerate}

\section{Related Work}
\label{sec:related}

\paragraph{Voice activity detection.}
Classic detectors model speech and noise statistically \citep{sohn1999vad}; neural detectors followed \citep{hughes2013rnnvad,zhang2013dbnvad}.
MarbleNet \citep{jia2021marblenet} is a small residual network of one-dimensional time-channel separable convolutions, the same blocks as the MatchboxNet command recogniser \citep{majumdar2020matchboxnet}, reported to match a larger detector with about a tenth of its parameters; NVIDIA NeMo \citep{kuchaiev2019nemo} ships its reference recipe, which we use with our data and small launch changes (Section~\ref{sec:recipe}).
Silero VAD \citep{snakers42021silerovad} is a pretrained multilingual detector widely used in open speech pipelines; pyannote.audio \citep{bredin2020pyannote} provides neural segmentation for diarization.
Benchmarks with dense speech labels exist \citep{chaudhuri2018avaspeech,stylianou2025librivad}; our searches found none for Tajik. A multilingual benchmark built from manually labelled FLEURS test files was announced with the FireRedVAD detector \citep{xu2026fireredasr2s}, but it does not list its languages, reports only pooled scores and is not yet released. We found no published Tajik VAD other than the one released with this report.

\paragraph{Noise data.}
MUSAN \citep{snyder2015musan} provides noise, music and speech recordings for training robust speech models; we use its noise and music parts as non-speech.

\paragraph{Tajik speech.}
Public Tajik speech data is small; FLEURS \citep{conneau2022fleurs} includes Tajik read sentences. Our own speech recognition and synthesis work uses larger in-house read-speech collections, one of which is the source of the speech here.

\section{Data}
\label{sec:data}

\paragraph{Speech.}
The speech comes from our Tajik audio collection of \SrcClips{} high-fidelity clips (\SrcRawHours{} hours), mostly audiobook narration by a small number of readers.
An earlier preparation pipeline for our speech synthesis work cut each clip into chunks where Silero VAD found speech, kept the chunks that also passed a signal-to-noise gate of \SnrDb{}~dB, and grouped the chunks into speakers by clustering speaker embeddings.
This gave \SrcChunks{} chunks, \SrcHours{} hours, in \SpkTotal{} speaker clusters.
The gate is selective: on \GateShards{} sampled shards the kept chunks cover \GateKeepPct\% of the speech duration Silero found, so the speech side is the cleaner part of the recordings.
We cut every chunk into non-overlapping \SegMs{}~ms windows, the input length of MarbleNet, and drop a shorter remainder; every window inside a chunk is labelled speech.

\paragraph{Background.}
Non-speech is MUSAN noise (\MusanNoise{} files, a subset of the corpus taken from a public mirror) and music (\MusanMusic{} files) \citep{snyder2015musan}, cut the same way.
MUSAN files are split \MusanTrainPct/\MusanTestPct{} into training and test by file before cutting, so no recording is in both, and background windows are drawn file by file, every window of a file in turn, until their total duration matches the speech in each split. The test background therefore comes from a small number of files; we did not record how many, or the mix of noise and music.
We did not use MUSAN speech, which is English.

\paragraph{Split.}
\SpkHeld{} of the \SpkTotal{} speaker clusters, chosen by a seeded shuffle, are held out; all their windows form the speech side of the test set.
Table~\ref{tab:data} gives the counts.
The test set is small (\AllValHours{} hours) because it holds every window of the eight held-out clusters and no more; these clusters are small, with \SpValHours{} of the \SpTrainHoursAll{} hours of speech.
It was also the validation set during training: its loss was logged every epoch, but neither the evaluated model nor any setting was chosen with it (Section~\ref{sec:recipe}).

\begin{table}[t]\centering\footnotesize\setlength{\tabcolsep}{4pt}
\begin{tabular}{lrr}
\toprule
 & Training & Test \\
\midrule
Speakers & \SpkTrain{} & \SpkHeld{} \\
Speech segments & \SpTrainSegs{} & \SpValSegs{} \\
Background segments & \BgTrainSegs{} & \BgValSegs{} \\
All segments & \AllTrainSegs{} & \AllValSegs{} \\
Hours & \AllTrainHours{} & \AllValHours{} \\
\bottomrule
\end{tabular}
\caption{Training and test data. Each segment is a \SegMs{}~ms window. Speech is Tajik narration, mostly audiobooks; background is MUSAN noise and music. The test speaker clusters are not in training, but a real speaker may appear in both.}
\label{tab:data}
\end{table}

\section{Training}
\label{sec:recipe}

We train MarbleNet 3x2x64 from random weights with the NeMo reference configuration for segment VAD \citep{kuchaiev2019nemo}, changing only the data paths, the number of epochs (\EpochsRef{} to \Epochs) and the settings for a single-GPU launch (Table~\ref{tab:recipe}).
Training ran for \Epochs{} epochs on one GPU.
The released and evaluated model is the one at the end of training, which NeMo saves by default; we did not select an epoch. NeMo's default callback also kept the three checkpoints with the lowest test loss, but they were not used. The file on the Hub is the end-of-training model (its checksum is in our records).

\begin{figure}[t]
\centering
\includegraphics[width=\columnwidth]{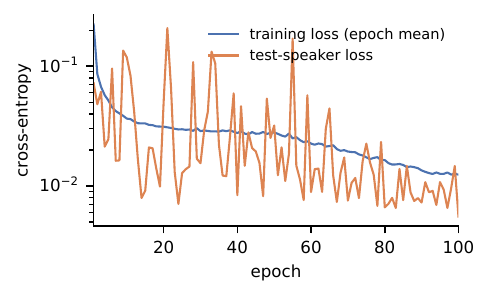}
\caption{Training loss (mean per epoch) and loss on the held-out speaker clusters, log scale.}
\label{fig:loss}
\end{figure}

Figure~\ref{fig:loss} shows the training loss and the loss on the held-out speaker clusters.
The test loss falls from \ValLossFirst{} after the first epoch to \ValLossFinal{} after the last, which is also its lowest point, but it is noisy: in the second half of training it reaches \ValLossMaxLate{}.
The final model therefore benefits from ending on a good epoch; a run stopped a few epochs earlier could score lower.
We did not repeat training with other seeds.

\begin{table}[t]\centering\footnotesize\setlength{\tabcolsep}{4pt}
\begin{tabular}{ll}
\toprule
Setting & Value \\
\midrule
Model & MarbleNet 3x2x64, \ParamsK{}K parameters \\
Start & random weights \\
Input & \Nmfcc{} MFCCs of a \SegMs{}~ms segment \\
Optimiser & SGD, momentum \Momentum{}, weight decay \Wd{} \\
Learning rate & \Lr{}, \WarmupPct{}\% warm-up, \HoldPct{}\% hold, \\
 & \Sched{} (power \Power{}) to \MinLr{} \\
Batch, epochs & \Batch{}, \Epochs{} (\StepsPerEpoch{} steps each) \\
Augmentation & shift up to \ShiftMs{}~ms, \\
 & white noise $\NoiseMin{}$ to $\NoiseMax{}$~dB, \\
 & SpecAugment: \FreqMasks{} frequency, \TimeMasks{} time \\
 & and \RectMasks{} rectangle masks \\
Toolkit & NVIDIA NeMo \NemoVer{}, one H100 GPU \\
\bottomrule
\end{tabular}
\caption{Training settings, read from the run's configuration. They are the NeMo reference settings for this model; we changed the data, the number of epochs and the single-GPU launch settings.}
\label{tab:recipe}
\end{table}

\section{Results}
\label{sec:results}

\paragraph{Protocol.}
Both detectors judge each of the \EvalN{} test segments, \EvalSpeechN{} speech and \EvalBgN{} background, as speech or not.
Our model takes the more likely of its two classes for the segment.
Silero VAD (package version \SileroVer, its TorchScript model) is run on each segment as a separate \SileroBits-bit audio file, starting from a fresh state each time, with its default settings: threshold \SileroThr, minimum speech \SileroMinSpeech{}~ms, minimum silence \SileroMinSil{}~ms and padding \SileroPad{}~ms; a segment counts as speech if the speech Silero finds covers at least \SileroRatio\% of it. Our model reads the same audio as floating-point samples. In the evaluation script a Silero error would count as non-speech; the result file does not record whether any occurred.
Both run on CPU.

\paragraph{Results.}
Table~\ref{tab:results} gives the results.
Our model makes \MbErr{} errors (\MbFn{} missed speech, \MbFp{} background called speech), an F1 of \MbFone; Silero makes \SiErr{} (\SiFn{} and \SiFp), an F1 of \SiFone.
The bootstrap intervals do not overlap, but they treat the segments as independent, which they are not, so they understate the uncertainty.
Silero's errors are about \ErrRatio{} times as many, and they fall on both sides: it misses \SiMiss\% of the speech and calls \SiFa\% of the background speech.

\begin{table}[t]\centering\footnotesize\setlength{\tabcolsep}{3pt}
\begin{tabular}{lrr}
\toprule
 & Ours & Silero VAD \\
\midrule
F1 & \MbFone{} & \SiFone{} \\
\quad 95\% interval & [\MbFoneLo{}, \MbFoneHi{}] & [\SiFoneLo{}, \SiFoneHi{}] \\
Precision & \MbPrec{} & \SiPrec{} \\
Recall & \MbRec{} & \SiRec{} \\
Accuracy & \MbAcc{} & \SiAcc{} \\
Miss rate & \MbMiss{} & \SiMiss{} \\
False alarm rate & \MbFa{} & \SiFa{} \\
\midrule
Speech missed & \MbFn{} & \SiFn{} \\
Background as speech & \MbFp{} & \SiFp{} \\
All errors & \MbErr{} & \SiErr{} \\
\bottomrule
\end{tabular}
\caption{Test results on the held-out speaker clusters, in percent except the error counts (\EvalSpeechN{} speech and \EvalBgN{} background segments). Both detectors judge the same segments against the same labels. The intervals resample segments and treat them as independent, so they are too narrow (see Limitations).}
\label{tab:results}
\end{table}

\section{Discussion}
\label{sec:discussion}

The gap of \FoneGap{} F1 points is large on this test, but four properties of the test favour our model and one favours Silero, and we cannot separate their effects with the files we have.

\paragraph{The labels follow a convention our model was trained on.}
A window is labelled speech if it lies inside a chunk that Silero, run on the whole recording, found to be speech and that passed a signal-to-noise gate.
A window that falls on a short pause inside such a chunk is still labelled speech.
Our model learned this convention from the training speakers; Silero, judging the window alone, may correctly find little speech in it and be counted wrong.
Some of Silero's \SiFn{} missed segments may be of this kind; we did not listen to them. In the other direction, the speech side was chosen where Silero, with the whole recording as context, found speech, which favours Silero.

\paragraph{The background is easy and unlike real use.}
Background segments are MUSAN noise and music.
There is no silence, no breathing, no room tone from the same recordings and no speech in another language, which are the cases a detector meets in calls. The same is true of training: our model never saw silence as a class, so its behaviour on pauses in real calls is unknown.
Some MUSAN music has singing, which a general detector may reasonably call speech; part of Silero's \SiFp{} false alarms may be this.

\paragraph{The segments are short and isolated.}
Silero is designed to run over a stream and to smooth its decisions over time; here it sees \SegMs{}~ms with no context and starts from a fresh state each time.
MarbleNet was trained on exactly this input.

\paragraph{The speakers are clusters.}
The held-out speakers are automatic clusters, not known people, so a held-out cluster may share a speaker or a recording session with a training cluster; the files cannot rule this out.

What the result does show is that a model with \ParamsK{}K parameters, trained for about \TrainMin{} minutes on one GPU, separates Tajik read speech from noise and music almost perfectly; on this data, model size is not the limiting factor. Nothing here shows that it learned anything specific to Tajik rather than speech against noise and music in general.
Whether it helps in a real pipeline depends on a test it has not had: frame-level labels made by people on real Tajik recordings, with silence, overlapping speakers and telephone audio, scored in the streaming setting where Silero is normally used.

\section{Release}
\label{sec:release}

\paragraph{What we release.}
The model is on the Hugging Face Hub as \texttt{\HFRepo} in NeMo format, which includes its configuration, together with the result file of the comparison in Table~\ref{tab:results}.
Access is given on request: the repository is public, and each request is approved by us.
The data-preparation, training and evaluation scripts are available on request; the speech data is not part of this release.

\paragraph{Licence.}
Our model is offered under the Saidzoda model licence: organisations with revenue need a paid licence, while startups and individuals without revenue may use it free of charge until they earn from it.
MarbleNet and its NeMo recipe are released by NVIDIA under the Apache 2.0 licence; our model was trained from random weights and contains no third-party weights. The MUSAN background audio is used with attribution \citep{snyder2015musan}.
The Tajik speech comes from our audio collection \texttt{Tohirju/tajik-audio}, which is published separately with its own access terms and is not part of this release.
Access requests go through \texttt{ai.saidzoda.com/access}.

\paragraph{How to use it.}
Load the model with NeMo as a segment classifier, feed \SegMs{}~ms windows of \SampleRateK~kHz audio, and smooth the decisions over time before cutting a stream.
The model never saw silence or room tone as a class, so test it on pauses in your own audio, and until it has been tested on real recordings with people's labels, keep a general detector as a fallback.

\section{Conclusion}

A MarbleNet detector with \ParamsK{}K parameters, trained from random weights on Tajik read speech and MUSAN noise and music, reaches an F1 of \MbFone{} on \SpkHeld{} held-out speaker clusters, against \SiFone{} for Silero VAD on the same segments.
The test labels come from a Silero-based pipeline, the background is noise and music only, and Silero is run outside its normal streaming setting, so this is evidence that the model learns the task on this data, not that it is the better detector.
The missing evaluation is human frame-level labels on real Tajik recordings.

\section*{Limitations}
\label{sec:limits}

\paragraph{No human labels.}
Speech labels come from Silero VAD plus a signal-to-noise gate applied to whole recordings, and background labels from the corpus a file belongs to. No person checked any segment, and we have no frame-level labels, so we cannot report detection error over time or boundary accuracy.

\paragraph{One narrow domain.}
All speech is clean Tajik narration, mostly from audiobooks, from one collection; all background is MUSAN. Conversational, telephone, far-field and noisy speech, silence, and speech in other languages are not tested.

\paragraph{Statistics.}
The test set has \EvalN{} segments from \SpkHeld{} speaker clusters, and the segments are consecutive windows of the same recordings. The intervals in Table~\ref{tab:results} resample segments as if independent and are too narrow; the evaluation wrote per-segment predictions, but we did not keep them, so we cannot run a paired test or resample by speaker cluster or by background file; and there is one training seed. Silero misses exactly as many speech segments as it wrongly calls speech (\SiFn{} each); without the per-segment predictions we cannot check why.

\paragraph{Test set seen during training.}
The test set was the validation set: its loss was logged each epoch and decided which three intermediate checkpoints NeMo kept, but not which model was evaluated, which is the final one. The curve is noisy, and the final epoch happens to be the lowest.

\paragraph{Baseline setting.}
Silero VAD is run with default settings on isolated segments. Tuning its threshold, or running it on the full recordings and reading off the segments, could narrow the gap; we did not try either.

\section*{Use of AI Assistants}

We used AI assistants (Anthropic Claude models) to write data-processing, training and analysis scripts, to search for and check references, and to draft parts of the text.
The authors designed the study and directed the training and evaluation, which AI agents carried out and logged; the authors take full responsibility for the content.
Every number in this report is generated by a script from logged files, and each reference was checked against its arXiv, ACL Anthology or DOI record or, for software, its repository.
AI assistants are not authors.

\section*{Acknowledgements}

We thank NVIDIA for access to the NVIDIA Inception programme, through which the training compute for this work was provided.

\bibliography{refs}
\bibliographystyle{acl_natbib}

\end{document}